\documentclass[aps,physrev,reprint,amsmath,amssymb,superscriptaddress,longbibliography,floatfix]{revtex4-2}
\usepackage{graphicx,booktabs,times}
\usepackage[hidelinks]{hyperref}
\newcommand{\papertitle}{A pole--zero spectral principle and  zeron pairing in correlated superconductors}
\newcommand{\abstracttext}{
Poles of the Green's function typically determine properties of single-particle excitations. Recent work showed that in the strong-impurity limit of a correlated insulator, an interaction-driven zero of the Green's function can manifest as an in-gap excitation (a \textit{zeron}), making the zero accessible to spectroscopy. Here we ask whether this connection generalizes beyond a single excitation. We establish a pole-zero spectral principle for \textit{constrained} many-body systems. We show that poles of the propagator favored by the constraint coincide with zeros of the space excluded by it, and that the coupling between them maps each constrained eigenspace bijectively onto the corresponding zero space. We apply this principle to the pairing of two zerons. For a repulsive Hubbard plaquette, virtual hopping binds two zerons into a nearest-neighbor spin singlet. The resulting binding energy admits a dual description in terms of poles in the favored sector and zeros in the excluded sector. We discuss the significance of this local pairing mechanism to superconductivity in cuprates and nickelates.
}
\newcommand{\bind}{\Delta_{\mathrm{bind}}}
\newcommand{\polespace}[1]{\mathcal{P}_{#1}}
\newcommand{\zerospace}[1]{\mathcal{Z}_{#1}}
\newcommand{\ket}[1]{\lvert #1\rangle}

\newcommand{\singlefigure}[3]{%
  \begin{figure}[!htbp]
    \centering\includegraphics[width=\columnwidth]{journal_figures/#1}
    \caption{#2}\label{#3}
  \end{figure}}
\newcommand{\widefigure}[4]{%
  \begin{figure*}[tbp]
    \centering\includegraphics[width=#2\textwidth]{journal_figures/#1}
    \caption{#3}\label{#4}
  \end{figure*}}
  {\begin{table}[!htbp]\caption{#1}\label{#2}\centering\small}%
  {\end{table}}
\hypersetup{pdftitle={\papertitle},pdfauthor={Chandan Setty},bookmarksnumbered=true}

\begin{document}
\title{\papertitle}
\author{Chandan Setty}
\affiliation{Department of Physics and Astronomy, Iowa State University, Ames, Iowa 50011, USA}
\affiliation{Ames National Laboratory, U.S. Department of Energy, Ames, Iowa 50011, USA}

\begin{abstract}\abstracttext\end{abstract}
\maketitle
\raggedbottom
\section{Introduction}
In a Landau Fermi liquid, a pole of the electron Green's function near the Fermi surface identifies a long-lived quasiparticle. Its position gives the energy for adding or removing an electron relative to the chemical potential, and its residue gives the spectral weight carried by that excitation~\cite{LifshitzPitaevskii1980}. Strong Coulomb interactions can reduce this residue to zero, eliminating the coherent peak from the electron spectrum. More generally, Mott insulators, Kondo insulators, and quantum spin liquids illustrate distinct ways in which interactions reorganize the low-energy degrees of freedom~\cite{Ima98.1,Riseborough2000,SavaryBalents2017}. When a quasiparticle pole is lost, what physical information does the electron Green's function preserve?

We focus on the simplest case of Mott insulators, where the electron Green's function retains non-trivial structure even within the insulating gap~\cite{phillips2010, Wen2006, dzyaloshinskii2003}. Although the spectral weight vanishes throughout the gap, the electron-addition and electron-removal contributions to the Green's function can cancel at particular energies and momenta. The resulting \emph{zeros} can form contours in energy--momentum space~\cite{dzyaloshinskii2003}. Several studies of Mott physics have explored how these zeros relate to the poles of the electron Green's function and what they reveal about the physical properties of Mott systems~\cite{AGD2012, dzyaloshinskii2003, Volovik2003, Gurarie2011,Gurarie2011-2, Vishwanath2018, Setty-Luttinger2020, Setty-Luttinger2021, Setty2021Dilute, SettyZeros2024, SettyZeros2024-2, SettyZeros2024-3, Setty2021-Luttinger-Kondo, Setty-Si-2023, Si-Hu-2021,  Sangiovanni2023,Sangiovanni2024,Si-ChenZeros2024, Mitra-Setty2026,
Sangiovanni2025, Martin2024,Fabrizio2023, 
Xu2015,Blason2024,Pasqua2024,Pasqua2025,
Luaces2025, SakaiMotomeImada2009,Fabrizio2023, Koegel2026}.

The physical significance of these zeros and their measurability has come into sharper focus in the context of correlated topological systems~\cite{SettyZeros2024, SettyZeros2024-2, Setty-Si-2023, SettyZeros2024-3, Si-Hu-2021, Phillips2023, Luaces2025, Mitra-Setty2026}. In a band insulator, the ground-state one-electron correlation matrix is the projector onto the occupied Bloch states, and the momentum dependence of poles encodes the band topology through response functions~\cite{Qi-Zhang2011, Hasan-Kane2010, Moore2010, Vishwanath2018-RMP, Bradlyn-Cano2021}. In an correlated insulator, zeros of the electron Green's function can themselves carry topological information~\cite{Volovik2003, Gurarie2011, Gurarie2011-2, Vishwanath2018, Setty-Si-2023, SettyZeros2024, SettyZeros2024-2, SettyZeros2024-3,  Sangiovanni2023, Sangiovanni2024, Fabrizio2024-2, Martin2024, Phillips2023, Koegel2026}. However, it remains unclear whether and under what conditions this information is physically meaningful, or how it manifests itself in measurable responses. These questions are especially pressing because Green’s-function zeros carry no spectral weight of their own and are difficult to detect directly with ordinary spectroscopic and response probes.

In earlier work, we proposed that impurity spectroscopy can reveal Green's function zeros and their topology in a Mott insulator~\cite{Mitra-Setty2026}. At half filling, a sufficiently attractive impurity binds a second electron on the impurity site, leaving a compensating hole in the surrounding Mott insulator. Adding an electron to refill this hole creates a \emph{zeron}, an in-gap excitation whose energy approaches a value fixed by a Green's-function zero in the limit of strong attraction~\cite{Mitra-Setty2026}. We interpreted the in-gap spectral weight observed in cuprates by scanning tunneling microscopy (STM) and angle-resolved photoemission spectroscopy (ARPES)~\cite{Wen2024,Wang2021-2,Zhou2021-2, Eskes} as already existing signatures of zerons~\cite{Mitra-Setty2026}. A direct test of this interpretation would be to track the in-gap peak in local tunneling spectra and determine whether its energy saturates as the impurity potential becomes more attractive. Thus, a single zeron shows how a Green's-function zero can manifest by fixing the energy of an electron-addition pole in the limit of strong impurity attraction. Similar argument holds for a repulsive impurity.

Does this connection systematically generalize from one in-gap excitation to the full spectrum of a constrained Hamiltonian? Here we establish a pole--zero spectral principle that relates two ways of probing the same system. Consider a constraint that non-perturbatively restricts the configurations available to a finite many-body system. We usually find its excitation energies from the poles of the propagator within the retained space. We show that these same energies can be read from the response in the space excluded by the constraint. Our \emph{pole--zero spectral principle} states that, at every energy outside the spectrum of the parent Hamiltonian in the symmetry sector under consideration, the constrained propagator has a pole if and only if the parent Green's function projected onto the excluded space has a zero. The coupling between the two spaces maps the constrained eigenspace bijectively to the space of states whose projected response vanishes. The zeros therefore encode the level spacings, eigenstates and degeneracies of the constrained spectrum at these energies.

We apply this principle to the pairing of two zerons. The possibility of pairing when electronic quasiparticles lose coherence has long motivated studies of doped Mott systems and Luttinger surfaces~\cite{Wen2006,YamajiImada2011,Sakai,SakaiHidden2016,Sakai2018,Setty-Luttinger2020,Setty-Luttinger2021,PhillipsYeoHuang2020}. Related work has examined pair binding in repulsive Hubbard clusters and the role of Green's-function zeros in particle--hole binding~\cite{Tsai,Fabrizio2024}. For zerons the physical question can be posed in terms of two electron additions. Once one electron has refilled a doped hole, does it cost less to refill a neighboring hole than to refill an equivalent hole far away? In our repulsive Hubbard plaquette model, virtual hopping lowers the energy of the neighboring singlet enough to make the second addition favorable relative to distant refilling. The spectral principle gives this energy gain a direct meaning in the ``charge-transfer" sector excluded/disfavored by the constraint. Measured from the same one-zeron initial state, the zero for the neighboring singlet occurs at a lower addition energy than the zero for distant refills. Their separation is precisely the binding energy in the ``doped-Mott" sector favored by the constraint.

Our result establishes that, in the plaquette model, the in-gap excitations created by refilling doped holes can themselves bind into a spin singlet. This raises the question of whether zerons can participate in superconductivity in doped cuprates or nickelates. Establishing such a mechanism in either family would require identifying zerons in the low-energy spectrum and showing that their pairs can move through the lattice and develop macroscopic phase coherence with a finite superfluid stiffness. For the cuprates, a further question concerns the symmetry of the pair. Binding on a single bond leaves open what favors opposite signs of the pair amplitude on horizontal and vertical bonds, as required for \(d_{x^2-y^2}\) superconductivity.

In Sec.~\ref{sec:principle} we establish the pole--zero spectral principle. Section~\ref{sec:impurity} illustrates the map for a single zeron at an attractive impurity. We then follow the same pair of added electrons through the two sectors, first obtaining the binding energy from the total energies in the doped-Mott sector in Sec.~\ref{sec:p} and then recovering it from charge-transfer zeros in Sec.~\ref{sec:q}. In Sec.~\ref{sec:discussion} we discuss what this local binding problem suggests for correlated cuprates and nickelates~\cite{Wen2006,WangLeeGoodge2024,Kourkoutis2021}. The question for superconductivity is whether such pairs can move coherently at finite doping.

\section{The pole--zero spectral principle}\label{sec:principle}
When a term in the Hamiltonian sets an energy scale much larger than the kinetic energy, it can be more useful to begin with the eigenstates of the dominant term than with those of the clean band. For example, a deep minimum in a disorder potential can bind charge in a localized orbital while other electrons remain mobile. Motion within the host can then leave the bound charge in place, whereas a hop that releases it costs energy. Strong on-site repulsion gives a second example. Below half filling, an electron can hop to an empty site within the manifold of states with no double occupancy. A hop that creates a doubly occupied site costs the on-site repulsion. In either case we treat the dominant term nonperturbatively. Its eigenvalues distinguish configurations/eigenstates that participate in low-energy motion (favorable to the constraint) from those accessible only at a large energy cost (unfavorable to the constraint).
The separation between the two manifolds is an energy cost: it is the additional energy a configuration pays under the constraint. When this cost is finite, hopping can mix penalized configurations into a low-energy eigenstate. As the penalty increases at fixed hopping, the weight of these configurations tends to zero, and the state becomes confined to the retained manifold. Within that manifold, the Hamiltonian can still mix configurations and give rise to distinct energy levels. We ordinarily find these levels and their degeneracies by diagonalizing the Hamiltonian within the retained manifold.

Can we identify those same levels from the response in the manifold that the constraint excludes? To answer this question, we compare two Green's functions. The first describes propagation confined to the retained manifold, and its poles give the constrained energy levels. For the second, we prepare a superposition of penalized configurations, propagate it under the parent Hamiltonian through both manifolds, and evaluate the amplitude to return to each penalized configuration. We show that, whenever the parent Green's function is finite at a constrained level, there is a nonzero superposition for which every such return amplitude vanishes. The energy of this zero identifies the constrained level, and the number of independent superpositions with zero return gives its degeneracy.

\subsection{Partition of the Hilbert space by the constraint}\label{sec:parent}
We denote the Hamiltonian of the finite system before imposing the constraint by \(H\) and refer to it as the parent Hamiltonian. We introduce a Hermitian operator \(H_c\) that assigns a dimensionless penalty to each of its eigenstates. Only penalty differences matter. We subtract the lowest eigenvalue of \(H_c\) so that its least penalized states have penalty zero. We define \(P\) as the orthogonal projector onto these retained states and \(Q=1-P\) as the projector onto the penalized sector. We also use \(P\) and \(Q\) to denote their ranges. Let \(\delta_c>0\) be the smallest penalty in \(Q\). A positive energy scale \(\lambda\) controls the separation:
\begin{equation}
 H_\lambda=H+\lambda H_c . \label{eq:penalty}
\end{equation}
The constraint selects which states belong to \(P\). Their common penalty fixes only one contribution to their energy. The terms in \(H\) that act within \(P\) can split their energies.

We resolve the two bands in Fig.~\ref{fig:constraint}(a) by writing the Hamiltonian in block form. Let \(H_P=PHP|_P\) and \(H_Q=QHQ|_Q\) act within their respective spaces, \(h_Q=QH_cQ|_Q\), and \(T=QHP\). Applied to a state in \(P\), \(T\) selects precisely the component that \(H\) sends into \(Q\). The reverse coupling is \(T^\dagger\). In the order \((P,Q)\),
\begin{equation}
 H_\lambda=
 \begin{pmatrix}H_P&T^\dagger\\ T&H_Q+\lambda h_Q\end{pmatrix}.
 \label{eq:penaltyblocks}
\end{equation}
Each horizontal line in Fig.~\ref{fig:constraint}(a) is an energy level of one diagonal block of Eq.~(\ref{eq:penaltyblocks}). The lower band shows the spectrum of \(H_P\). The upper band shows the spectrum of \(H_Q+\lambda h_Q\) for a penalty strength \(\lambda\) large enough to separate the bands. Both have internal level spacings, drawn schematically. The arrow represents the coupling \(T\) that mixes the two sets of states when both sectors are accessible.

For an eigenstate with components \(x\in P\), \(y\in Q\) and bounded energy \(E\), the second row gives \(y=(E-H_Q-\lambda h_Q)^{-1}Tx\). For a normalized state at bounded energy, the weight in the penalized sector vanishes as \(\|y\|^2=O(\lambda^{-2})\), since every eigenvalue of \(h_Q\) is at least \(\delta_c\). The first row then reduces to \(H_Px=Ex\) as \(\lambda\to\infty\). Thus \(H_P\) is the Hamiltonian of the surviving low-energy states. A constrained state \(\ket p\) is one of its eigenstates, generally a superposition of many states with the minimum penalty.
The constraint selects the configurations retained in \(P\). Although these configurations share the same minimum penalty, the Hamiltonian \(H_P\) acting within \(P\) can split their energies, as illustrated in Fig.~\ref{fig:constraint}(a). We now ask how these levels appear in the response of the excluded sector \(Q\).

\widefigure{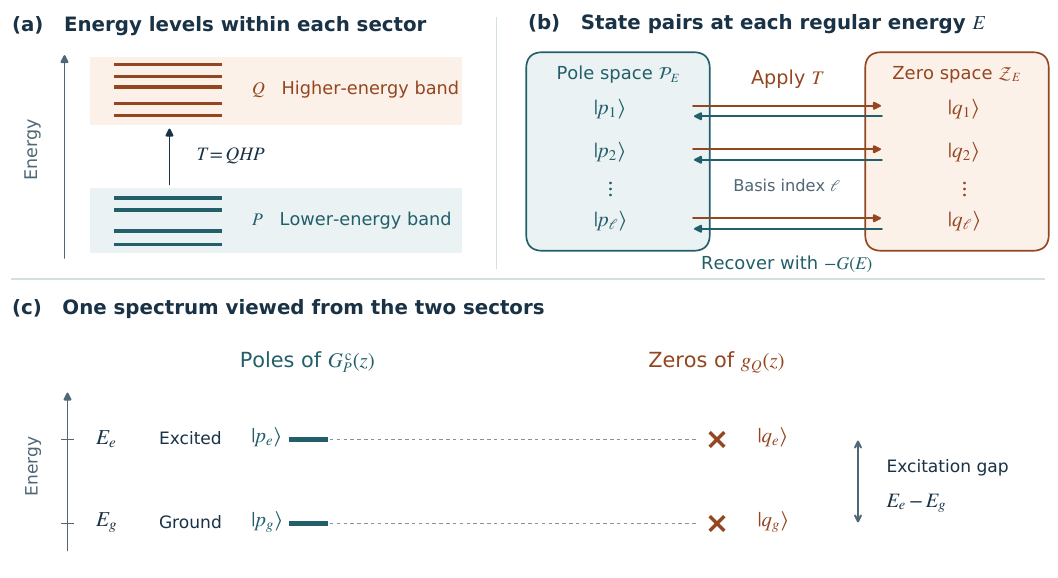}{0.99}{The pole--zero spectral principle for states and energies. (a) Schematic energy levels in the two sectors before mixing. The lower band shows the levels of \(H_P\), the upper band those of \(H_Q+\lambda h_Q\), and the arrow gives the coupling \(T=QHP\) between them. The penalty separates the two bands while allowing distinct levels within each. (b) A real energy \(E\) is regular if it lies outside the spectrum of the parent \(H\) in the sector considered, so \(G(E)=(E-H)^{-1}\) exists. At each regular constrained level, the diagram pairs basis kets in the pole space \(\polespace{E}=\ker(EI_P-H_P)\) and the zero space \(\zerospace{E}=\ker g_Q(E)\). The subscript \(\ell\) labels a state at that energy. The dots allow for additional pairs when the level is degenerate. On each row \(T\) maps \(\ket{p_\ell}\) to \(\ket{q_\ell}\), and \(-G(E)\) recovers \(\ket{p_\ell}\). Figures~\ref{fig:chain} and \ref{fig:both} resolve the contributions to one such partner. (c) Each regular constrained level gives a pole of \(G_P^{\rm c}\) (bar) and a zero of \(g_Q\) (cross) at the same energy. The two rows show the ground level \(E_g\) and an excited level \(E_e\), with their paired kets. The vertical arrow shows the excitation energy \(E_e-E_g\) in either spectrum.}{fig:constraint}

\subsection{One level viewed from the two sectors}\label{sec:return}

Suppose we know the energy and state of a level in the retained sector \(P\). Can we identify that same level from the response to a source in the excluded sector \(Q\)? To answer this question, we compare two propagators. The first confines propagation to \(P\). The second places the source in \(Q\) and measures the amplitude to return to \(Q\), while allowing propagation through both sectors under the parent Hamiltonian \(H\). Accordingly, we define the two propagators as
\begin{align}
 G_P^{\rm c}(z)&=(zI_P-H_P)^{-1},\nonumber\\
 g_Q(z)&=QG(z)Q|_Q,\qquad G(z)=(z-H)^{-1}.
 \label{eq:defs}
\end{align}
Here \(I_P\) is the identity on \(P\), the superscript \({\rm c}\) denotes constrained propagation, and \(z=E+i0^+\) specifies the retarded limit at real energy \(E\). We call \(E\) \emph{regular} if it differs from every eigenenergy of the parent \(H\) in the space under consideration. In a symmetry-resolved calculation, this condition applies within the common symmetry sector of the parent and the constraint. At a regular energy, \(G(E)=(E-H)^{-1}\) exists even if the constrained propagator \(G_P^{\rm c}\) has a pole there.

At a given regular energy \(E\), Fig.~\ref{fig:constraint}(b) relates two spaces of kets (`ker' refers to the null-space of a matrix),
\begin{equation}
 \polespace{E}=\ker(EI_P-H_P),\qquad
 \zerospace{E}=\ker g_Q(E).
 \label{eq:polezerospace}
\end{equation}
A nonzero ket in \(\polespace{E}\) is a constrained eigenstate satisfying \(H_P\ket p=E\ket p\). A nonzero ket in \(\zerospace{E}\) is a source in \(Q\) whose response at \(E\) vanishes in every \(Q\) configuration. Figure~\ref{fig:constraint}(b) pairs the kets at a fixed energy. Panel~(c) shows how these pairs are ordered in energy.

We first construct the zero source associated with a given constrained eigenstate. Let \(\ket p\) be a normalized state in \(\polespace{E}\), so that it contributes \(\ket p\langle p\rvert/(z-E)\) to \(G_P^{\rm c}(z)\). When the parent Hamiltonian acts on \(\ket p\), the component retained in \(P\) is \(E\ket p\). The component in \(Q\) is precisely what is discarded by the constraint. With \(T=QHP\), we denote this component by \(\ket q=T\ket p\). Thus
\begin{equation}
 H\ket p=E\ket p+\ket q,\qquad
 (E-H)\ket p=-\ket q .
 \label{eq:departure}
\end{equation}

What response does this particular source produce? At energy \(E\), the stationary response to \(\ket q\) is the ket \(\ket u\) satisfying \((E-H)\ket u=\ket q\). Equation~(\ref{eq:departure}) already supplies a solution, \(\ket u=-\ket p\). Since \(E\) is regular, the solution is unique. The full response therefore lies entirely in \(P\), and its projection onto \(Q\) vanishes,
\begin{equation}
 G(E)\ket q=-\ket p,\qquad
 g_Q(E)\ket q=0 .
 \label{eq:forward}
\end{equation}
The first equality gives the return arrow in Fig.~\ref{fig:constraint}(b): applying \(-G(E)\) to the source recovers the original ket, including its amplitude and phase.

To see why the forward map is \emph{one-to-one}, suppose that two distinct constrained kets \(\ket{p_1}\) and \(\ket{p_2}\) at the same energy \(E\) produce the same source. Their difference \(\ket r=\ket{p_1}-\ket{p_2}\) is then nonzero. Since both kets have energy \(E\), \(H_P\ket r=E\ket r\). Since their sources are identical, \(T\ket r=0\). Acting with the full Hamiltonian on their difference therefore gives
\[
 H\ket r=H_P\ket r+T\ket r=E\ket r .
\]
This would make \(E\) an eigenenergy of the parent \(H\), contradicting regularity. Distinct constrained kets must therefore produce distinct sources. The same argument shows that every nonzero constrained ket produces a nonzero source.

We can also see explicitly what cancels in the \(Q\)-sector response. Let \(\ket\beta\) be any basis state in \(Q\), and let \(\ket m\) denote a parent eigenstate of energy \(E_m\). Resolving the return amplitude into contributions from the parent eigenstates gives
\begin{equation}
 \langle\beta|G(E)|q\rangle
 =\sum_m\frac{\langle\beta|m\rangle\langle m|q\rangle}{E-E_m}=0 .
 \label{eq:proofreturn}
\end{equation}
Individual terms can be nonzero. The same source makes their sum vanish for \emph{every} output \(\ket\beta\) in \(Q\), while the full response remains \(-\ket p\). The zero energy locates the constrained level, and the source direction identifies a state within that level.

\subsection{Inverse map, level multiplicities, and excitation energies}\label{sec:proof}

We have established that each constrained eigenstate produces a distinct zero source. Could \(g_Q(E)\) also have a zero source that no constrained eigenstate produces? To prove that the map is \emph{onto}, suppose that such a source exists. Let \(\ket q\) be a nonzero ket in \(\zerospace{E}\) at a regular energy \(E\), and assume that \(T\ket p=\ket q\) has no solution in \(\polespace{E}\).

Consider the full response to this source and set \(\ket p=-G(E)\ket q\). This ket is nonzero because \(G(E)\) is invertible. Moreover, \(Q\ket p=-g_Q(E)\ket q=0\), so \(\ket p\) lies entirely in \(P\). We can now determine both its energy and its source by projecting the single equation \((E-H)\ket p=-\ket q\) onto the two sectors. Its \(P\) projection gives \(E\ket p-H_P\ket p=0\), because the source lies in \(Q\). Its \(Q\) projection gives \(-T\ket p=-\ket q\), because the response ket lies in \(P\). Hence
\begin{equation}
 H_P\ket p=E\ket p,\qquad T\ket p=\ket q .
 \label{eq:back}
\end{equation}
We assumed that no constrained eigenstate at energy \(E\) maps to our chosen source \(\ket q\). Yet the first equality shows that \(\ket p=-G(E)\ket q\) is such an eigenstate, and the second shows that \(T\) maps it to \(\ket q\). This contradicts our assumption. Since we could have started with any \(\ket q\in\zerospace{E}\), the map is onto. Together, the two directions give
\begin{equation}
 \ket p\in\polespace{E}\quad
 \mathop{\rightleftarrows}\limits^{T}_{-G(E)}\quad
 \ket q\in\zerospace{E} .
 \label{eq:bijection}
\end{equation}

The bijection holds at each regular energy \(E\). If \(E\) lies outside the spectrum of \(H_P\), both spaces contain only the zero vector. A nondegenerate constrained level has one independent zero source. At a degenerate level, we may choose a basis of constrained kets \(\ket{p_\ell}\). Their images \(\ket{q_\ell}=T\ket{p_\ell}\) are linearly independent because the map is one-to-one, and they span the zero space because it is onto. Each row of Fig.~\ref{fig:constraint}(b) represents one such pair. Thus \(\dim\polespace{E}=\dim\zerospace{E}\), even when the full sectors \(P\) and \(Q\) have different dimensions.

The zero energies also preserve the ordering and spacings of the regular constrained levels. In particular, suppose the constrained ground energy \(E_g\) is regular. Equation~(\ref{eq:forward}) gives a zero at \(E_g\). If a regular zero occurred below \(E_g\), Eq.~(\ref{eq:back}) would produce a constrained eigenstate below the ground state. Hence \(E_g\) is the lowest regular zero. If the first distinct excited level \(E_e\) is also regular, the spacing between the two lowest distinct regular zeros is precisely the constrained excitation gap \(E_e-E_g\), as shown in Fig.~\ref{fig:constraint}(c).

\subsection{Constrained spectrum from a vanishing \(Q\) response}

Can we find a constrained energy and its associated zero source if all we know is the response \(g_Q(E)\) in the excluded sector? In the preceding proof, we began with a constrained eigenstate \(|p\rangle\) at a known energy \(E\). The coupling \(T=QHP\) then gave us the particular source \(|q\rangle=T|p\rangle\) whose return to \(Q\) vanishes at that energy. We now ask how to find both the energy and the source directly from \(g_Q(E)\), before we know which constrained state they represent.

At a fixed probe energy \(E\), each column of \(g_Q(E)\) gives the amplitudes to return to all configurations in \(Q\) for one input configuration. Preparing a superposition of inputs adds the corresponding columns with the same coefficients. For example, if the source is \(|q\rangle=\sum_\alpha c_\alpha|\alpha\rangle\), its return amplitude in an output configuration \(|\beta\rangle\) is
\[
   \langle\beta|g_Q(E)|q\rangle
   =\sum_\alpha \langle\beta|g_Q(E)|\alpha\rangle c_\alpha .
\]
A zero occurs when the \emph{same} coefficients \(c_\alpha\) make the return amplitude vanish for \emph{every} output \(\ket{\beta}\) in \(Q\). To find this combination, we consider all normalized sources \(\ket q\) at a given regular energy \(E\) and ask which one gives the smallest return in \(Q\). We denote the minimum norm of this return by \(s(E)\). In an orthonormal basis of \(Q\), it equals the smallest singular value of the response matrix \(g_Q(E)\), denoted by \(\sigma_{\min}[g_Q(E)]\),
\begin{equation}
   s(E)=
   \min_{\substack{\ket q\in Q\\ \lVert q\rVert=1}}
   \bigl\lVert g_Q(E)\ket q\bigr\rVert
   =\sigma_{\min}\!\left[g_Q(E)\right].
   \label{eq:qminimum}
\end{equation}
We fix the source norm to unity so that a small return cannot be obtained simply by reducing the source strength. A zero of \(s(E)\) therefore identifies a finite input whose return amplitudes cancel in every \(Q\) configuration. 
Scanning over regular energies \(E\) then identifies both the constrained level and its zero source. An energy at which \(s(E)=0\) is a constrained eigenenergy. At that energy, a right singular vector with zero singular value gives the coefficients \(c_\alpha\), including their relative amplitudes and phases, that produce the cancellation. For a nondegenerate level, this determines the normalized source up to an overall phase. For a degenerate level, the right singular vectors with zero singular value span the zero space \(\mathcal{Z}_E\). Finding these combinations requires the full response matrix, including its off-diagonal elements.

 The regularity condition is essential for our argument. If \(T\ket p=0\), a constrained eigenstate \(\ket p\) is also an eigenstate of the full Hamiltonian at that energy and can be invisible to a source in \(Q\). We therefore check regularity in the same charge and symmetry sector when applying the pole-zero spectral principle summarized below.

 \emph{Pole--zero spectral principle:} At each regular energy \(E\), a pole of the constrained/favored \(P\)-sector propagator occurs if and only if the excluded \(Q\)-sector Green's function has a zero at the same energy. The coupling \(T=QHP\) maps the constrained eigenspace bijectively onto the zero space. See Fig.~\ref{fig:constraint}(b,c) which summarizes this principle.
\section{A single zeron at an attractive impurity}\label{sec:impurity}

In Sec.~\ref{sec:principle} we showed how a zero of the Green's function in the excluded sector manifests as the pole of a constrained many-body state.  How does this energy enter an electron-addition spectrum in correlated insulators? As a warm up to illustrate this principle and answer this question, we consider the example of a single zeron at an attractive impurity in a Mott insulator~\cite{Mitra-Setty2026}. At half filling, a sufficiently attractive impurity binds a second electron, leaving a hole in the surrounding system. Adding an electron to refill this hole creates the zeron --- an in-gap excitation whose properties are determined by Green's
function zero in the presence of a non-perturbative constraint (e.g., an impurity potential that we study here), and produces a peak inside the Mott gap.
The position of this peak is set by the energy difference between the state with the hole and the state after it is refilled. We therefore apply the pole--zero spectral principle twice, first to the initial state and then to the final state with one additional electron. In the strong-impurity limit, each state has a corresponding zero in the excluded sector, and the difference between the two zero energies gives the energy of the zeron peak that becomes visible in spectroscopy. The electron-addition matrix element determines which host orbitals carry its spectral weight.

\subsection{Hole formation at an attractive impurity}
We specialize the constraint to the occupation of an attractive impurity in a half-filled Mott insulator. We label the attractive impurity (the dopant) by \(d\). A sufficiently attractive impurity binds two electrons there, forming a doublon. Transfer of the second electron to the impurity leaves the host one electron below half filling. An electron supplied by a tunneling probe can fill that hole while the impurity remains doubly occupied. In the impurity Hubbard model of Mitra \emph{et al.}~\cite{Mitra-Setty2026}, an addition peak inside the parent charge gap approaches a finite energy as the potential is made arbitrarily strong. The \emph{zeron} here is the electron-addition excitation when its limiting energy is tied to an interacting Green's-function zero. We first identify the two charge spaces selected by the impurity, then derive this connection to the peak.

In our notation the one-impurity Hamiltonian of Ref.~\cite{Mitra-Setty2026} is \(H+v_d n_d\), with 
\begin{align}
 H={}&-\sum_{\langle ij\rangle,\sigma}
    (t_{ij}c^\dagger_{i\sigma}c_{j\sigma}+{\rm H.c.})\nonumber\\
 &+U\sum_i n_{i\uparrow}n_{i\downarrow}
    +h(N_\uparrow-N_\downarrow) . \label{eq:parenthubbard}
\end{align}
Here \(c^\dagger_{i\sigma}\) creates an electron on site \(i\) with spin \(\sigma\), \(n_{i\sigma}=c^\dagger_{i\sigma}c_{i\sigma}\), \(n_i=\sum_\sigma n_{i\sigma}\), and \(N_\sigma=\sum_i n_{i\sigma}\). Each hopping bond is counted once, with its reverse supplied by the Hermitian conjugate. \(U>0\) is the local repulsion. The reference uses a nearest-neighbor chain and includes a Zeeman energy \(h\). We set \(h=0\) in all cluster calculations and use units with \(\hbar=1\). We denote the signed impurity potential by \(v_d=-D_{\rm imp}<0\). We  reserve the notation \(V\) for the interaction between two zerons as discussed in subsequent section.

Since we choose an attractive impurity, adding a constant \(2D_{\rm imp}\) fixes a convenient common origin for the many-body energies. The result has exactly the form of Eq.~(\ref{eq:penalty}),
\begin{equation}
 H_\lambda=H+D_{\rm imp}(2-n_d),\quad
 H_c=2-n_d,\quad \lambda=D_{\rm imp} .
 \label{eq:oneconstraint}
\end{equation}
With two electrons on the impurity the penalty is zero. With one it is \(D_{\rm imp}\), and with none it is \(2D_{\rm imp}\). Consequently \(P=n_{d\uparrow}n_{d\downarrow}\) retains all configurations with a full impurity (``doped-Mott" space). \(Q=1-P\) contains the configurations in which charge has left it (``charge-transfer" space). On an \(L\)-site lattice with \(L\) electrons, the \(L-1\) remaining sites share \(L-2\) electrons in \(P\). This counting identifies the doped hole even when it is spread over several sites. Acting on a \(P\) state, \(T=QHP\) moves one impurity electron into the host at fixed total charge. A probe electron added to the host changes the total charge from \(L\) to \(L+1\). The open chain lets us follow both operations on the same set of sites.

\subsection{One hole on an open chain}\label{sec:chain}
We place the attractive impurity at the left end of an open four-site chain and label the sites \(d,1,2,3\) from left to right. Each bond has hopping \(t\). At large \(D_{\rm imp}\) the impurity holds two electrons. The top row of Fig.~\ref{fig:chain} identifies the initial and final states for electron addition. In the four-electron pole ket \(\ket{p_h}\), two electrons share the three host sites, leaving one hole. An external spin-up electron added at site 1 has a finite matrix element \(\langle p_f|c^\dagger_{1\uparrow}|p_h\rangle\) to the five-electron refilled ket \(\ket{p_f}\). This transition creates the zeron. The drawings show representative occupations of the full kets, which include motion on the three host sites.

\widefigure{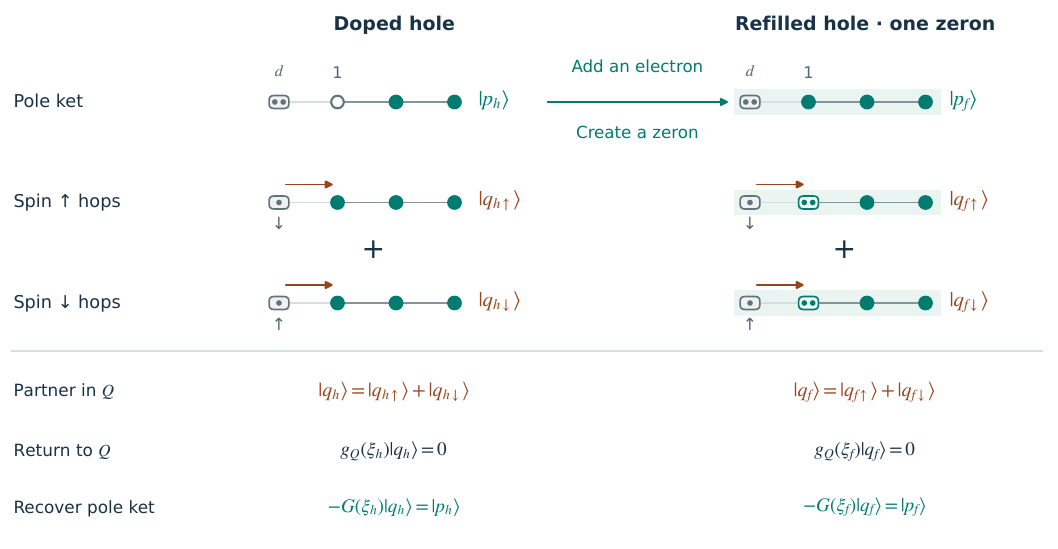}{1}{The state map of Fig.~\ref{fig:constraint}(b) on the open chain. In the top row, electron addition connects the hole state \(\ket{p_h}\) to the refilled state \(\ket{p_f}\). Electron number is conserved within each column. Each chain depicts a charge configuration present in the ket beside it. The orange arrows show the spin-up and spin-down hops from \(d\) to site 1, with the spin remaining on \(d\) indicated below. The plus sign combines the two contributions into the partner of the pole ket above them. The last two rows give its projected return and the inverse map to the pole ket.}{fig:chain}

In the right column of Fig.~\ref{fig:chain}, the constrained pole ket is \(\ket{p_f}\in\polespace{\xi_f}\), with \(\xi_f\) the energy of the refilled state. We choose the \(S_z=+1/2\) member of its doublet. The pictured component has both spins on \(d\) and one electron on each host site. If site 1 carries a down spin, an up electron can hop there from \(d\), leaving a down spin behind. If site 1 carries an up spin, a down electron can hop there, leaving an up spin behind. These are the two middle rows. The spin subscript labels the electron that hops. Both hopping processes conserve the five-electron charge.

There is only one bond out of \(d\), so the map \(T=QHP\) in this sector is exactly \(T_\uparrow+T_\downarrow\), where \(T_\sigma=-t\,Q c^\dagger_{1\sigma}c_{d\sigma}P\). Acting on the whole pole ket gives
\begin{align}
 \ket{q_{f\sigma}}&=T_\sigma\ket{p_f},\nonumber\\
 \ket{q_f}=T\ket{p_f}&=\ket{q_{f\uparrow}}+\ket{q_{f\downarrow}} .
 \label{eq:chainpartner}
\end{align}
Each component carries the amplitude and fermionic sign of its hop. Their coherent sum is the nonzero ket on the right side of Fig.~\ref{fig:constraint}(b), \(\ket{q_f}\in\zerospace{\xi_f}\). At \(\xi_f\), the two \emph{propagated} amplitudes cancel at every \(Q\) output. Thus \(g_Q(\xi_f)\ket{q_f}=0\), while the inverse arrow recovers \(\ket{p_f}=-G(\xi_f)\ket{q_f}\). The left column gives the corresponding pair \(\ket{p_h},\ket{q_h}\) at the four-electron energy \(\xi_h\). The energy to create the measurable zeron across the top row is \(\xi_f-\xi_h\).

\subsection{Charge-transfer zeros and impurity scattering poles}
The chain identifies the zero partners in the limit of a pinned impurity. To understand how a finite impurity potential approaches that limit, we return to the single-site scattering T-matrix result of Ref.~\cite{Mitra-Setty2026}. In the local scattering description, with the impurity represented by the momentum-independent vertex \(v_d\), the electron scattering amplitude is \(t_{\rm loc}(\omega)=[v_d^{-1}-G^{\rm el}_{\rm loc}(\omega)]^{-1}\), where \(G^{\rm el}_{\rm loc}\) is the local electron Green's function of the host and \(\omega\) is an electron energy. A finite in-gap pole that survives as \(v_d^{-1}\to0\) approaches a zero of that propagator. We apply Sec.~\ref{sec:principle} at each particle number to determine the many-body energies entering the electron-addition pole.

We first fix the particle number. The impurity penalty is supported entirely in \(Q\). We denote its restriction by \(W_Q=\lambda h_Q\), with \(h_Q=QH_cQ|_Q\) as in Eq.~(\ref{eq:penaltyblocks}). Let \(G_\lambda(z)=(z-H_\lambda)^{-1}\) and keep \(G=(z-H)^{-1}\) for propagation with the impurity switched off. The resolvent identity \(G_\lambda=G+G(\lambda H_c)G_\lambda\) sums repeated visits to the impurity. Between visits the amplitude to return to \(Q\) is \(g_Q\). Thus the scattering operator \(T_Q\) on \(Q\) obeys
\begin{align}
 T_Q &= W_Q+W_Qg_Q(z)T_Q,\nonumber\\
 T_Q(z;\lambda)&=[\lambda^{-1}h_Q^{-1}-g_Q(z)]^{-1}.
 \label{eq:Tscattering}
\end{align}
Multiplication of the first line by \(W_Q^{-1}\) gives the second. Here \(T_Q\) sums repeated scattering, while \(T=QHP\) in Eq.~(\ref{eq:departure}) is a single transfer out of \(P\). Substitution gives the full propagation in the presence of the impurity,
\begin{equation}
 G_\lambda(z)=G(z)+G(z)Q T_Q(z;\lambda) QG(z).
 \label{eq:scatteredres}
\end{equation}
These are exact many-body identities for this Hamiltonian. In particular, \(h_Q\) retains the distinct penalties for a singly occupied and an empty impurity.

At a finite-\(\lambda\) eigenenergy \(E_\lambda\) away from a parent pole, there is a scattering source \(\ket{q_\lambda}\ne0\) for which
\begin{equation}
 g_Q(E_\lambda)\ket{q_\lambda}
 =\lambda^{-1}h_Q^{-1}\ket{q_\lambda} .
 \label{eq:poletozero}
\end{equation}
This is the condition that the inverse of \(T_Q\) have a null vector. For a normalized impurity eigenstate \(\psi_\lambda\), the associated source is proportional to \(W_Q Q\psi_\lambda\). The eigenvalue equation gives \(\psi_\lambda=G(E_\lambda)W_Q Q\psi_\lambda\), whose \(Q\) projection yields Eq.~(\ref{eq:poletozero}). We normalize this source to unit length. If \(E_\lambda\) approaches a finite regular energy \(\xi\), its return tends to zero since \(h_Q^{-1}\) is bounded. The limiting source belongs to \(\zerospace{\xi}\), and \(-G(\xi)\ket q\) gives its partner in \(\polespace{\xi}\). Conversely, a regular constrained level gives this zero by Sec.~\ref{sec:proof}, and the finite-energy levels of \(H_\lambda\) approach the constrained spectrum by Eq.~(\ref{eq:penaltyblocks}). Equivalently, taking the limit of Eq.~(\ref{eq:Tscattering}) at nonsingular \(z\) gives
\begin{equation}
 T_Q(z;\infty)=-g_Q(z)^{-1}.
 \label{eq:unitaryT}
\end{equation}
A regular zero of \(g_Q\) is a pole of this limiting \(T_Q\) and manifests as a zeron. Both are measured from the same many-body energy origin.

\subsection{Spectral weight for electron addition}
The last equation determines where a scattering pole occurs in a fixed charge sector. A tunneling measurement instead connects consecutive charge sectors. We prepare an initial ground state \(i\) with \(N\) electrons and add an electron in a chosen host orbital \(\alpha\) with spin \(\sigma\). Its creation operator is \(c^\dagger_{\alpha\sigma}\). Let \(f\) label an eigenstate with \(N+1\) electrons. In the electron-addition Green's function its contribution has the form
\begin{equation}
 \frac{|\langle f,N+1|c^\dagger_{\alpha\sigma}|i,N\rangle|^2}
 {\omega-[E_f^{N+1}(\lambda)-E_i^N(\lambda)]+i0^+},
 \label{eq:additionbridge}
\end{equation}
where both energies and both states belong to \(H_\lambda\). For the cluster calculations we quote canonical addition energies. To compare with a probe frequency measured from a chemical potential, one subtracts that chemical potential from each addition energy. The constant added in Eq.~(\ref{eq:oneconstraint}) cancels. If the two limiting levels are regular, their absolute energies are the zeros \(\xi_i^N\) and \(\xi_f^{N+1}\) of their respective projected propagators. The limiting electron pole is at
\begin{equation}
 \omega_{\rm add}=\xi_f^{N+1}-\xi_i^N .
 \label{eq:zeronadd}
\end{equation}
The numerator of Eq.~(\ref{eq:additionbridge}) determines the electron-addition spectral weight. A zeron on the hole-filling branch requires an in-gap transition with finite electron-addition weight in this limit. Thus the return amplitude can vanish in charge-transfer space at a fixed total charge while tunneling into the doped hole gives a peak at the difference of two energies. For the open chain in Fig.~\ref{fig:chain} at \(U/t=4\), the zeron peak lies just inside the lower edge of the clean-chain gap. To locate it within the spectrum, we take the clean removal threshold \(\omega_-\) as the energy origin and the gap width \(\omega_+-\omega_-\) as the unit of energy, where \(\omega_+\) is the clean addition threshold. On this scale the gap extends from \(0\) to \(1\), and the zeron peak occurs at
\[
   \frac{\omega_{\rm add}-\omega_-}{\omega_+-\omega_-}
   \simeq 0.035 ,
\]
which is \(3.5\%\) of the gap width above the removal edge. As discussed in Ref.~\cite{Mitra-Setty2026}, this number depends on the impurity density and hopping in the thermodynamic limit. Adding a spin-up electron at site~1 reaches this refilled state with spectral weight
\(\bigl|\langle p_f|c^\dagger_{1\uparrow}|p_h\rangle\bigr|^2\simeq 0.393\).
Having identified the energy and spectral weight of the first refill, we now ask whether it costs less for a second electron to refill a neighboring hole than a distant one.

\section{Binding of two zerons in the doped-Mott subspace}\label{sec:p}
A single impurity identifies the electron addition that creates a zeron. To test whether two zerons bind, we ask whether, once the first hole has been refilled, it costs less to refill a neighboring hole than an equivalent hole far away. We call a pair of neighboring square plaquettes coupled by electron hopping a \emph{contact}. Each plaquette contains one attractive impurity. Plaquettes 1 and 2 form one contact, and plaquettes 3 and 4 form a second, identical contact. There is no hopping between the two contacts. Starting with the hole on plaquette 1 refilled, we add the second electron either to plaquette 2 on the same contact (near) or to plaquette 3 on the other contact (far) [see Figs.~\ref{fig:read},~\ref{fig:arr}]. Both additions therefore start from the same state of the same Hamiltonian and differ only in which hole the second electron refills.

\subsection{The microscopic Hamiltonian for the near and far placements}\label{sec:geometry}
We compare neighboring and distant additions in a single Hamiltonian containing four square plaquettes, each with the attractive-impurity constraint of Sec.~\ref{sec:impurity}. Electron hopping connects squares 1 and 2 and, independently, squares 3 and 4. The two contacts \(12\) and \(34\) are identical and independent. With the first zeron on square 1, \emph{near} means filling square 2 of its own contact. \emph{Far} means filling square 3 of the other contact. The lattice and all its parameters are fixed during the comparison.
\widefigure{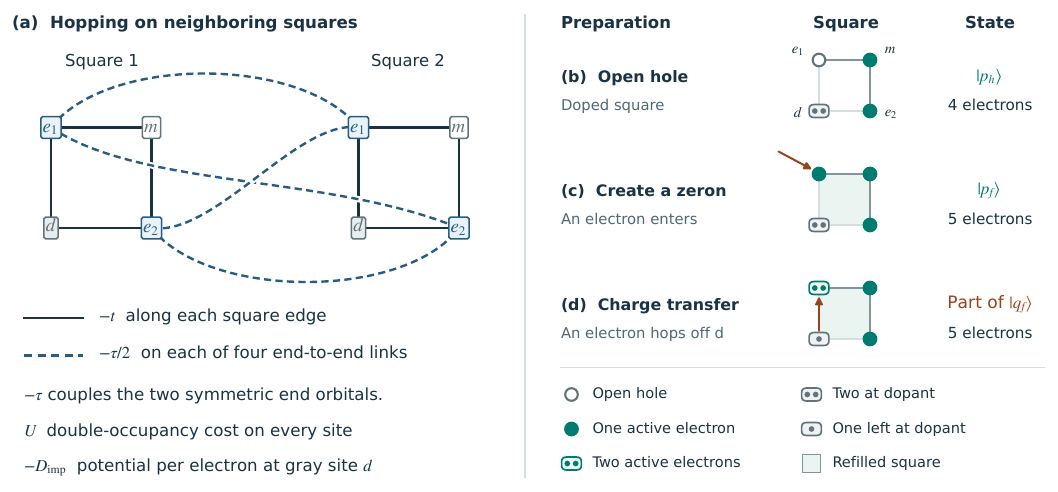}{1}{Microscopic contact and creation of a zeron. (a) Squares 1 and 2 are neighbors. For the distant refill, square 3 belongs to the identical, disconnected contact \(34\). The solid edges carry hopping \(-t\). The four dashed curves connect the ends that enter the even orbitals \(s_1,s_2\). Each curve has matrix element \(-\tau/2\) in either direction. Only labeled sites are endpoints. The curves specify the contact matrix elements schematically. (b)--(d) Representative occupations on an isolated square in the same orientation. The bonds incident on the pinned dopant are faint in \(P\). (b) The four-electron state \(\ket{p_h}\) has one active hole. (c) An external electron fills that hole and creates a zeron, reaching \(\ket{p_f}\). Pale green marks the refilled square. (d) At fixed charge, a dopant electron hops to an occupied end site. The orange arrow gives one contribution to \(\ket{q_f}=T\ket{p_f}\) in \(Q\). Both ends and both hopping spins enter the full source.}{fig:read}
Figure~\ref{fig:read}(a) shows the microscopic terms for one contact. On the sqaure plaquette, we label the sites in cyclic order \(d,e_1,m,e_2\). Each of the four edges has hopping \(t>0\), and double occupancy costs \(U\) at every site, including the dopant \(d\).
At zero field the contribution of an isolated square to the parent Hamiltonian is
\begin{equation}
\begin{aligned}
 H_a={}&-t\sum_{\langle ij\rangle,\sigma}
   (c^\dagger_{ai\sigma}c_{aj\sigma}+{\rm H.c.})\\
 &+U\sum_i n_{ai\uparrow}n_{ai\downarrow} .
\end{aligned}
 \label{eq:squareparent}
\end{equation}
Here \(i,j\) refer to sites on square \(a\), and each edge is counted once. An electron on the dopant lowers the energy by \(D_{\rm imp}>0\). Measuring the impurity energy from a full dopant, as in Eq.~(\ref{eq:oneconstraint}), gives the dimensionless penalty for the four squares,
\begin{equation}
 H_c=\sum_{a=1}^4(2-n_{ad}).
 \label{eq:squarepenalty}
\end{equation}
In the strong-impurity limit, the constraint in Eq.~(\ref{eq:squarepenalty}) pins two electrons on each dopant. 

To isolate the role of virtual exchange in binding two zerons, we choose
a contact that suppresses direct hopping of a single zeron between
neighboring plaquettes. With the dopant occupation pinned, the two sites
adjacent to \(d\), denoted \(e_1\) and \(e_2\), form the ends of the
active chain \(e_1\)--\(m\)--\(e_2\). We couple the plaquettes through
a single tunneling channel attached to these two ends. Reflection about
the \(d\)--\(m\) diagonal exchanges \(e_1\) and \(e_2\), so a channel
that is even under this reflection couples to the two ends with equal
amplitude and phase. The corresponding normalized orbital on plaquette
\(a\) is
\begin{equation}
 s_{a\sigma}=\frac{c_{ae_1\sigma}+c_{ae_2\sigma}}{\sqrt{2}} .
 \label{eq:contact}
\end{equation}
A hopping amplitude \(-\tau\) between the contact orbitals gives a
matrix element \(-\tau/2\) on each of the four interplaquette links
in Fig.~\ref{fig:read}(a). We restrict the contact to the ends by
choice of geometry. Within each plaquette, \(m\) remains coupled to
both ends by the hopping \(-t\).
For the isolated plaquette at \(U=8t\), exchanging \(e_1\) and \(e_2\)
in the ground states obtained by exact diagonalization leaves the
four-electron hole state unchanged and reverses the sign of the
five-electron refilled state. The amplitudes to create a zeron through
\(e_1\) and \(e_2\) therefore have opposite signs and cancel in the
even contact orbital. Electrons can still hop virtually through excited
plaquette states, generating an exchange interaction when both
neighboring holes are refilled.
More generally, a contact with an odd component on each plaquette would allow a single
zeron to hop. In that case, testing for binding would require comparing
the lowest two-zeron singlet energy with the energy of two widely
separated zerons, each free to lower its energy by moving.

For the contact specified above, we can now ask whether that energy gain favors refilling two neighboring holes.
With \((a,b)=(1,2),(3,4)\) in the contact sum, the microscopic Hamiltonian of Eq.~(\ref{eq:penalty}) is
\begin{equation}
\begin{aligned}
 H&=\sum_{a=1}^4 H_a-\tau\sum_{(a,b),\sigma}
   (s^\dagger_{a\sigma}s_{b\sigma}+{\rm H.c.}),\\
 H_\lambda&=H+D_{\rm imp}H_c,\qquad \lambda=D_{\rm imp}.
\end{aligned}
 \label{eq:fourham}
\end{equation}
Here \(H\) is the parent without the impurity potential, and \(H_\lambda\) includes it. The chosen energy origin adds the same constant \(8D_{\rm imp}\) to the four-square energy in every charge sector. The two contacts are disconnected, and the only microscopic interaction is the on-site repulsion \(U\).

In the strong-impurity limit \(P=\prod_a n_{ad\uparrow}n_{ad\downarrow}\) pins a doublon on every square, and \(Q=1-P\) contains every configuration with at least one depleted impurity. Projecting Eq.~(\ref{eq:fourham}) onto \(P\) leaves a three-site chain \(e_1,m,e_2\) on each square, the two contact hoppings in Eq.~(\ref{eq:fourham}), and an additive \(U\) per pinned corner. The constants cancel from all addition and binding energies. They are included when locating absolute zeros of \(g_Q\). In \(P\) we solve the two contacts independently. Before either addition their electron counts are \((N_{12},N_{34})=(8,8)\), including the pinned corners. After the first addition they are \((9,8)\). The second produces \((10,8)\) for neighboring refills and \((9,9)\) for distant refills. Each final state has eighteen electrons. This decomposition allows us to evaluate both placements from the same two-square Hamiltonian.

\subsection{The electron that creates a zeron on one square}\label{sec:local}
The two placements differ in which square accepts the second electron. To identify the local transition common to both, we first isolate a square by setting \(\tau=0\). At four electrons, two are pinned at \(d\) and two share the three active sites. The open circle in Fig.~\ref{fig:read}(b) shows the hole in one configuration of the quantum state. Adding a fifth electron fills that hole. The figure also shows a second operation, needed in the proof of Sec.~\ref{sec:proof}. Starting from the refilled square, an electron on the impurity can hop to the surrounding sites under the parent Hamiltonian, which permits the impurity occupation to change.

We write \(\ket h_i\) for the local singlet without a zeron on plaquette \(i\) and \(\ket{f_\sigma}_i\) for the refilled doublet with spin projection \(\sigma=\uparrow,\downarrow\). In Fig.~\ref{fig:read}(d), an electron already on the plaquette hops off the dopant. The active parts of the full-square pole kets in (b) and (c) are \(\ket h_i\) and \(\ket{f_\sigma}_i\), respectively, with the same pinned doublon on \(d\). Each allowed hop out of \(d\) acts on \(\ket{p_f}\) at fixed charge and contributes to \(\ket{q_f}\). It is the external electron addition in panel (c) that creates the zeron.

The two ends \(e_1,e_2\) of the active chain are exchanged by a reflection. The local hole singlet is even and the refilled doublet is odd. An electron created in the odd end orbital \(o_{i\sigma}^\dagger=(c^\dagger_{ie_1\sigma}-c^\dagger_{ie_2\sigma})/\sqrt{2}\) can therefore make this transition. Here \(c^\dagger\) creates a microscopic electron. Let \(\Pi_i\) project onto the three local states just defined. The effective creation operator and its connection to electron addition are
\begin{equation}
\begin{aligned}
 \hat z^\dagger_{i\sigma} &= \ket{f_\sigma}_i\,{}_i\!\langle h|,\\
 \Pi_i o^\dagger_{i\sigma}\Pi_i &= u\,\hat z^\dagger_{i\sigma},
 \quad u={}_i\!\langle f_\sigma|o^\dagger_{i\sigma}|h\rangle_i .
\end{aligned}
\label{eq:zeron}
\end{equation}
Acting on \(\ket h_i\), \(\hat z^\dagger_{i\sigma}\) creates one zeron. Acting on either member of the refilled doublet it gives zero. The pole weight seen by an electron in this orbital is \(|u|^2\). In Eq.~(\ref{eq:zeronadd}) the initial and final zeros are now \(\xi_h\) for four electrons and \(\xi_f\) for five. The pole reached by \(o^\dagger_{i\sigma}\) lies at \(\xi_f-\xi_h\). For example, at \(U=8t\) these two zeros lie at \(6.24519t\) and \(7.29229t\). The tunneling peak is at their difference, \(1.04710t\), inside the parent charge gap, with \(|u|^2=0.61433\) for the indicated spin. It is this electron-visible excitation that enters the two-zeron Hamiltonian.

\subsection{A second-quantized Hamiltonian for two zerons}
We restore the contact hopping \(\tau\) between squares 1 and 2 in Eq.~(\ref{eq:fourham}). Hopping between even end orbitals preserves the reflection symmetry of each square. Placing a zeron on square 1 or square 2 gives distinct pairs of reflection eigenvalues, so the matrix element for single-zeron hopping between these states vanishes.

The zeron number and spin operators on plaquette \(i\) are
\begin{equation}
 n_i^z=\sum_\sigma\hat z^\dagger_{i\sigma}\hat z_{i\sigma},\qquad
 \mathbf S_i=\tfrac12\sum_{\sigma\sigma'}
 \hat z^\dagger_{i\sigma}\boldsymbol\sigma_{\sigma\sigma'}\hat z_{i\sigma'} .
 \label{eq:znumber}
\end{equation}
Here \(\boldsymbol\sigma\) is the vector of Pauli matrices. Each plaquette supports at most one zeron in this manifold. Operators on distinct plaquettes carry the fermionic signs inherited from electron creation. Within this manifold, the two reflections, interchange of the squares, charge conservation, and spin rotation symmetry fix the allowed operators.

Starting from Eq.~(\ref{eq:fourham}), we pin the dopants and retain on each square the hole singlet \(\ket h\) and the refilled doublet \(\ket{f_\sigma}\) of Eq.~(\ref{eq:zeron}). For \(\tau\) small compared with the excitation energies reached by a contact hop, the leading process is a virtual hop into an excited state within \(P\) followed by a return hop, which can exchange the two spins while both dopants remain full. In the resulting contact Hamiltonian the difference between the singlet and triplet energy lowerings fixes the exchange \(J\), and the shift of the spin-averaged neighboring pair relative to distant refills fixes the density interaction \(V\), as derived in Appendix~\ref{app:virtual}.
\begin{equation}
 \begin{aligned}
 H_{\rm eff}={}& E_0+\Omega(n_1^z+n_2^z)\\
               &+ V\,n_1^zn_2^z+J\,\mathbf S_1\!\cdot\!\mathbf S_2 .
 \end{aligned}
 \label{eq:eff}
\end{equation}
At finite \(\tau\) the local configurations label states reached continuously from the isolated plaquettes. We denote the total energy of one contact by \(E_0\) before refilling and by \(E_1\) after its first refill, including both pinned-corner energies in each case. Their difference \(\Omega=E_1-E_0\) is the energy to create the first zeron. The density term contributes an energy \(V\) when both neighboring plaquettes carry a zeron, independent of their spins. A repulsion between the added charges contributes to this term. Exchange with \(J>0\) lowers the spin singlet. The microscopic calculation starts with on-site Coulomb repulsion \(U\) alone. To separate the two interactions it generates, we compare spin states at fixed placement and then compare placements at fixed total spin.

\subsection{Singlet and triplet on neighboring squares}\label{sec:pspin}
We first keep one refill on each of the two neighboring squares and compare their spin states. In both states the plaquettes have the same total charge and the density term in Eq.~(\ref{eq:eff}) contributes the same energy \(V\).

We order the fermion operators by plaquette, with plaquette 1 preceding plaquette 2. The spin-singlet operator is
\begin{equation}
 \mathcal D^\dagger_{12}=
 \frac{\hat z^\dagger_{1\uparrow}\hat z^\dagger_{2\downarrow}
       -\hat z^\dagger_{1\downarrow}\hat z^\dagger_{2\uparrow}}{\sqrt{2}} .
 \label{eq:zpair}
\end{equation}
Within the effective space it creates the normalized neighboring singlet from \(\ket{h,h}\). The operator \(\mathcal D^\dagger_{12}\mathcal D_{12}\) projects onto that singlet. The identity
\begin{equation}
 \mathbf S_1\!\cdot\!\mathbf S_2
   =\tfrac14 n_1^z n_2^z-\mathcal D^\dagger_{12}\mathcal D_{12}
\end{equation}
resolves the exchange interaction into its contribution to the singlet projector and a density term. With one zeron on each plaquette the spin product is \(-3/4\) in the singlet and \(+1/4\) in the triplet. Writing \(S\) and \(T\) as subscripts for the singlet and triplet, we obtain their total energies
\begin{align}
 E_S&=E_0+2\Omega+V-3J/4,\nonumber\\
 E_T&=E_0+2\Omega+V+J/4 .
 \label{eq:zelevels}
\end{align}
For the symmetric end contact, diagonalization of \(H_P\) in the ten-electron, \(S_z=0\) sector gives a singlet ground state \(\ket{p_S}\) and a triplet first excited state \(\ket{p_T}\). Their energy difference is \(E_T-E_S=J=0.00034099t\) at \(U=8t\) and \(\tau=0.05t\). Figure~\ref{fig:arr}(b) shows the two spin states. The two refilled squares share the same charge schematic,  but the relative sign between opposite spin arrangements distinguishes the singlet from the \(S_z=0\) triplet. To determine whether they also favor that the placement in the neighboring squares, we next compare two states with the same total spin.

\subsection{Binding relative to two distant zerons}\label{sec:binding}

In this subsection, we address the question whether once square 1 has been refilled, it cost less to refill square 2
beside it (bound) or square 3 far away (unbound). Figure~\ref{fig:arr}(a) compares these
two additions for the four-square Hamiltonian of
Eq.~(\ref{eq:fourham}). The zeron vacuum has sixteen electrons and one
active hole on each square. Refilling square 1 prepares the common
initial state: contact \(12\) has one zeron, contact \(34\) has none,
and the total energy is \(E_1+E_0\).

\widefigure{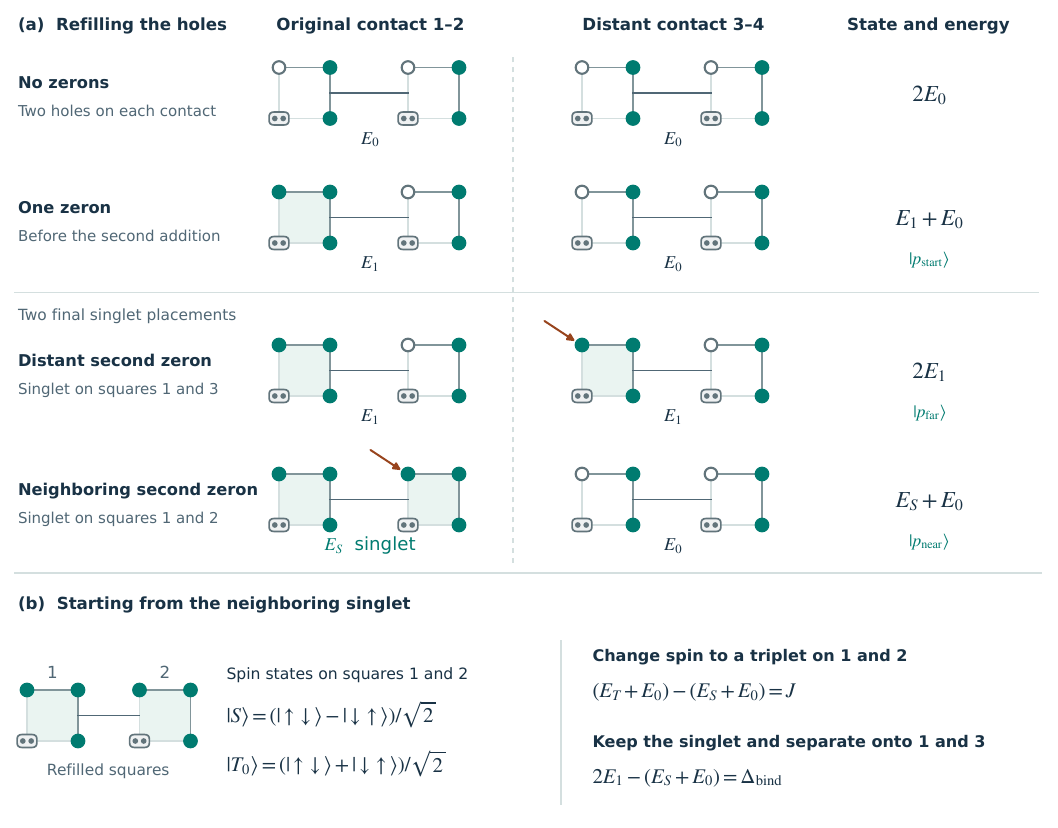}{1}{Two ways to refill a second hole in
\(P\). A line joins squares coupled by the orbital contact of
Fig.~\ref{fig:read}(a). (a) Starting from \(\ket{p_{\rm start}}\)
with square 1 refilled, addition to square 3 gives the distant singlet
\(\ket{p_{\rm far}}\), while addition to square 2 gives the neighboring
singlet \(\ket{p_{\rm near}}\). The last column gives the total energy
of both contacts. (b) Starting from the neighboring singlet of energy
\(E_S+E_0\), changing the spin state on the same bond to \(\ket{T_0}\)
costs \(J\), while separating the refills at fixed total spin costs
\(\bind\). The arrows in the neighboring spin kets denote the net
spins on squares 1 and 2, respectively.}{fig:arr}

Although we add the second electron in both cases, it makes the
\emph{first refill on contact \(34\)} if it enters square 3, and the
\emph{second refill on contact \(12\)} if it enters square 2. For
the neighboring placement we select the singlet described by
\(\mathcal D^\dagger_{12}\). The distant spins can also form a
singlet at energy \(2E_1\), since the two contacts are uncoupled.
We thus compare two eighteen-electron singlets. Writing the energy
of contact \(12\) first and that of contact \(34\) second, the
addition costs are
\begin{equation}
\begin{aligned}
 \mu_{\rm far}
 &= \underbrace{(E_1+E_1)}_{\text{square 3 refilled}}
    -\underbrace{(E_1+E_0)}_{\text{initial}}
  = E_1-E_0, \\[4pt]
 \mu_{\rm near}
 &= \underbrace{(E_S+E_0)}_{\text{square 2 refilled}}
    -\underbrace{(E_1+E_0)}_{\text{initial}}
  = E_S-E_1 .
\end{aligned}
\label{eq:costs}
\end{equation}

The first refill on a contact costs \(\Omega\), so
\(E_1=E_0+\Omega\). Two refills on the same contact contribute
\(2\Omega\), incur the spin-independent cost \(V\), and gain the
singlet exchange energy \(3J/4\). Substituting these energies gives
\[
\begin{aligned}
 \mu_{\rm far}
 &= (E_0+\Omega)-E_0
  = \Omega,\\
 \mu_{\rm near}
 &= (E_0+2\Omega+V-\tfrac34J)-(E_0+\Omega)\\
 &= \Omega+V-\tfrac34J .
\end{aligned}
\]
The binding energy is the amount saved by refilling the neighboring
hole~\cite{Tsai}. Taking the difference cancels the common refill
cost \(\Omega\),
\begin{equation}
\begin{aligned}
 \bind &= \mu_{\rm far}-\mu_{\rm near}\\
       &= \Omega-(\Omega+V-\tfrac34J)
        = \tfrac34J-V .
\end{aligned}
\label{eq:JV}
\end{equation}
The same difference in terms of the microscopic energies is
\begin{equation}
 \bind=(E_1-E_0)-(E_S-E_1)=2E_1-(E_S+E_0).
 \label{eq:Pbinding}
\end{equation}
The last expression compares the two final energies directly.
Figure~\ref{fig:arr}(b) distinguishes the two energetic tests:
\(J>0\) favors the singlet over the triplet on the same bond, while
\(3J/4>V\) favors the neighboring singlet over the distant singlet.
At fixed \(J\), an additional repulsion \(\delta V\,n_1^z n_2^z\)
raises both neighboring levels by \(\delta V\) and reduces \(\bind\)
by the same amount.

At \(\tau=0\), the plaquettes are independent, so
\(\mu_{\rm near}=\mu_{\rm far}\) and \(\bind=0\). Turning on weak
interplaquette hopping generates exchange and a spin-independent
repulsion. For the symmetric contact at \(U/t=8\),
Appendix~\ref{app:virtual} gives
\[
 \frac{J}{t}\simeq 0.13643\left(\frac{\tau}{t}\right)^2,
 \qquad
 \frac{V}{t}\simeq 0.03094\left(\frac{\tau}{t}\right)^2 .
\]
The singlet exchange gain exceeds the repulsion, giving
\(\bind/t=(3J/4-V)/t\simeq 0.07138(\tau/t)^2\).

At \(\tau/t=0.05\), the leading-order prediction \(\bind/t\simeq  1.7845\times10^{-4}\)
is 
\(0.07\%\) slightly above the exact diagonalization result of
\(1.7832\times10^{-4}\). In units of the first-refill energy
\(\Omega/t=1.047193\), the exact addition costs are
\[
 \frac{\mu_{\rm far}}{\Omega}=1,
 \qquad
 \frac{\mu_{\rm near}}{\Omega}
 =1-\frac{\bind}{\Omega}\simeq 0.99983 .
\]
Thus refilling square 2 beside the first zeron costs \(0.017\%\)
less than refilling the distant square 3. 
We next show how the spacing between
charge-transfer zeros gives the same near--far binding energy.
\section{Binding of two zerons in the charge-transfer space}\label{sec:q}
The energies in Fig.~\ref{fig:arr}(b) came entirely from propagation in the doped-Mott sector. We now prepare sources in the charge-transfer sector and follow the same singlet, triplet, and distant refills through the map \(\ket q=T\ket p\) of Fig.~\ref{fig:constraint}(b). We first identify the charge-transfer amplitudes whose return can cancel. We then determine the energies of that cancellation for two neighboring spin states and for two singlet placements.

\subsection{Two donors for one contact}
In the cluster calculations we use \(p_a\) and \(q_a\) as abbreviations for the kets \(\ket{p_a}\) and \(\ket{q_a}\), respectively.
On one contact the pole kets \(\ket{p_0}\), \(\ket{p_1}\), and \(\ket{p_S}\) describe the zeron vacuum, the one-zeron state, and the neighboring two-zeron singlet of Eq.~(\ref{eq:zelevels}), respectively. The two dopants remain full in all three states. From either dopant, an electron can move onto an active site of its own square. In Fig.~\ref{fig:chain} the two terms distinguished which spin left one impurity. Here we sum over spin on each square and label the two terms by the donating square, \(T=T_1+T_2\). As in Eq.~(\ref{eq:chainpartner}), the two contributions belong to a single pole ket. For column \(a=0,1,S\), we define \(\ket{q_{a,j}}=T_j\ket{p_a}\) for donor square \(j=1,2\). The partner of \(\ket{p_a}\) in Fig.~\ref{fig:constraint}(b) is their sum \(\ket{q_a}=\ket{q_{a,1}}+\ket{q_{a,2}}\).

\widefigure{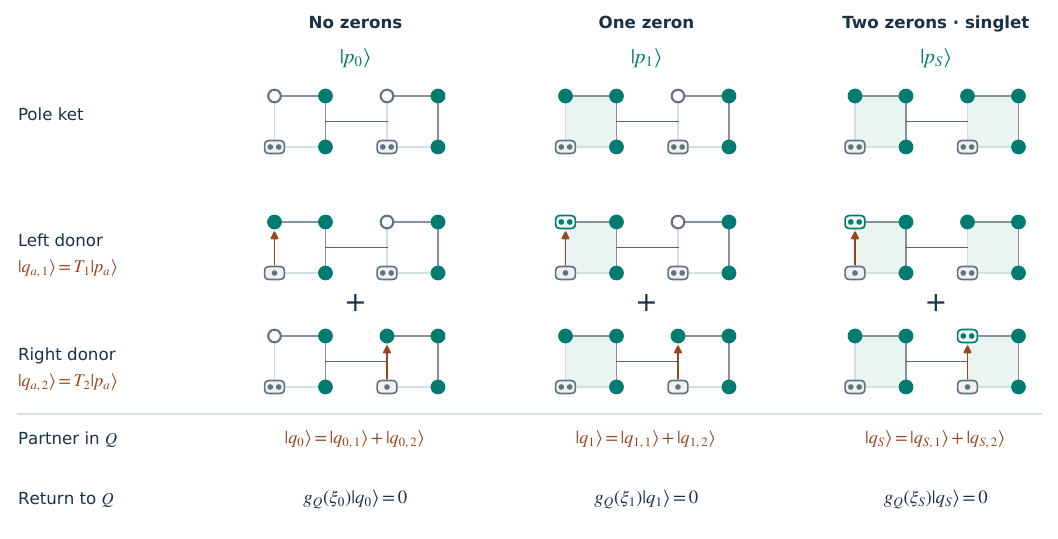}{1}{The two-donor counterpart of Fig.~\ref{fig:chain}. Each column identifies the pole ket \(\ket{p_a}\) and its partner \(\ket{q_a}\), with \(a=0,1,S\) from left to right. The first row counts zerons by showing which holes have been refilled. The next two rows release one electron from the left or the right dopant of that same contact. The depleted gray corner and the orange arrow locate the donor. A pair of green dots on an active site indicates double occupation. Each picture is one occupation component. The plus sign adds the two donor contributions to the source, with their spin and hopping amplitudes fixed by the state above them. The last line gives the return of their sum at the energy of the zero.}{fig:both}

\singlefigure{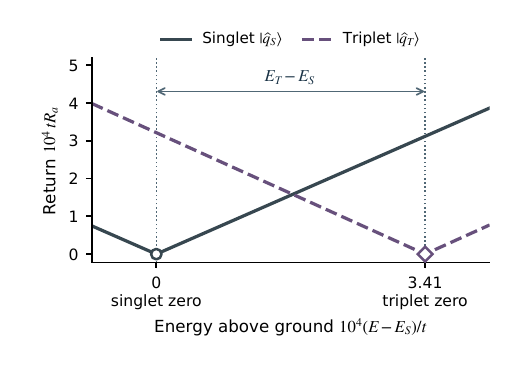}{Exchange splitting from the zeros of a single contact. Both refills occupy neighboring squares, as in the spin comparison of Fig.~\ref{fig:arr}(b). The curves use the normalized images of \(\ket{p_S}\) and \(\ket{p_T}\) under \(T\), labeled \(\ket{\widehat q_S}\) and \(\ket{\widehat q_T}\). A circle marks the zero for the singlet ground state and a diamond the zero for the first excited triplet in the \(S_z=0\) block. At each marked energy the other preparation gives a finite return. The horizontal axis measures energy above the independently calculated \(E_S\). The spacing measures the exchange, \(E_T-E_S=J=0.00034099t\). Here \(U=8t\), the symmetric end hopping is \(\tau=0.05t\), and the ordinate is the norm in Eq.~(\ref{eq:orderresponse}) in the indicated units.}{fig:ordered}

Each column in Fig.~\ref{fig:both} has a fixed electron number. The three columns correspond to eight, nine, and ten electrons, respectively. In the first column the hop can transfer an electron to an empty site. In the last column the same hop places an electron on an already occupied active site. The center column contains both such hopping processes.
Consider the neighboring singlet \(\ket{p_S}\) in the ten-electron
column. An electron can hop off either the left or the right dopant.
The plus sign in Fig.~\ref{fig:both} joins these two possibilities
into one charge-transfer source,
\(\ket{q_S}=T_1\ket{p_S}+T_2\ket{p_S}\). The two terms have different
dopants depleted, and their sum retains total spin zero because hopping
conserves spin.

To see how the singlet energy appears in the response to this source,
 consider one output configuration in which the left dopant is
depleted. Under the parent Hamiltonian, both terms in \(\ket{q_S}\)
can contribute an amplitude to this same output. At the regular
energy \(E_S\), the return map in Fig.~\ref{fig:constraint}(b) gives
\(G(E_S)\ket{q_S}=-\ket{p_S}\). Both dopants are full in
\(\ket{p_S}\), so the two amplitudes for finding the left dopant
depleted must sum to zero. The same cancellation holds for every
output configuration in \(Q\). Thus the singlet energy appears as
a zero of the charge-transfer response.
For each state \(\ket{p_a}\) in Fig.~\ref{fig:both}, the same argument
gives
\begin{equation}
\begin{aligned}
 g_Q(\xi_a)\ket{q_a}
 &= g_Q(\xi_a)T_1\ket{p_a}
  + g_Q(\xi_a)T_2\ket{p_a} \\
 &= 0, \qquad \xi_a=E_a .
\end{aligned}
\label{eq:cancel}
\end{equation}
We first compare the singlet and triplet zeros on the same contact.
Both belong to the ten-electron sector, so their spacing measures the
energy required to change the spin of the neighboring pair.

\subsection{Singlet and triplet zeros on one contact}\label{sec:qspin}
\widefigure{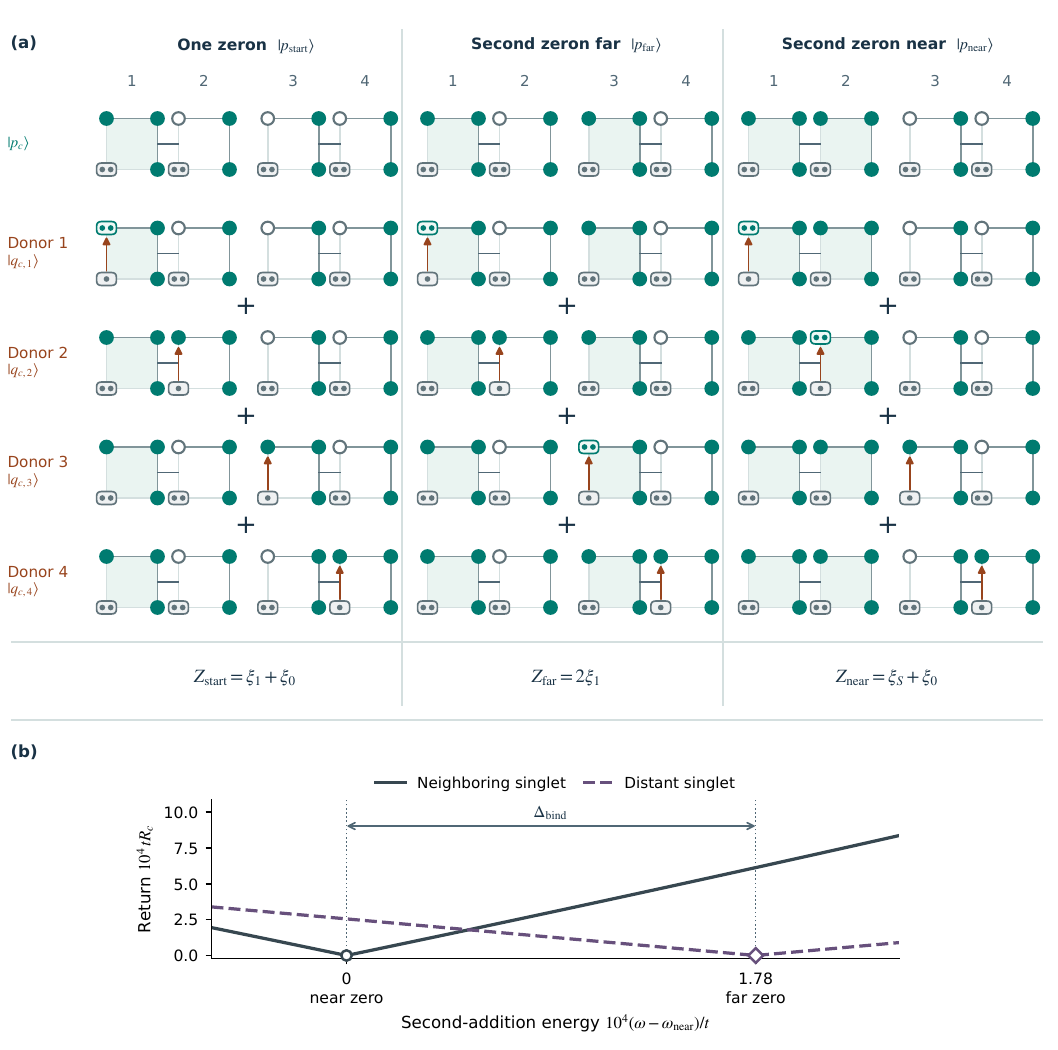}{1}{From a charge arrangement to its cancellation energy. (a) Each column shows the contributions to a single source. The first zeron is on square 1. The second is on distant square 3 in the middle column and neighboring square 2 in the right column. Just as in Fig.~\ref{fig:chain}, the pole ket at the top selects one partner. Here its four components \(\ket{q_{c,j}}\) come from the four donor squares and sum to \(\ket{q_c}\). Its propagated return vanishes at the absolute energy shown below it. (b) The two singlet placements in Fig.~\ref{fig:arr}(a), probed at the same second-addition energy \(\omega\) measured from the common initial state. Each curve is the norm of the full four-square return for a unit source. The neighboring singlet reaches zero first. The spacing between the two singlet zeros measures the separation energy, \(\Delta_{\rm bind}=3J/4-V\). Calculated for \(U=8t\), \(\tau=0.05t\).}{fig:fourread}
We return to the neighboring singlet and triplet of Sec.~\ref{sec:pspin}. Both constrained energies are regular in the ten-electron, \(S_z=0\) block. Since the transfer \(T\) conserves total spin, the two donors acting on \(\ket{p_S}\) prepare a singlet source, whereas acting on \(\ket{p_T}\) they prepare a triplet source. For each state \(a=S,T\), we normalize its image \(\ket{q_a}=T\ket{p_a}\) to obtain \(\ket{\widehat q_a}=\ket{q_a}/\|q_a\|\). We compare the two sources at the same absolute energy \(E\) by evaluating the norm of the projected return,
\begin{equation}
 R_a(E)=\|g_Q(E)\ket{\widehat q_a}\| .
 \label{eq:orderresponse}
\end{equation}
Figure~\ref{fig:ordered} shows the two cancellations. At \(E_S\), the returns from the two donors cancel at every output for the singlet source. The triplet source still gives a finite return. At \(E_T\), the triplet return vanishes and the singlet return is finite. Thus the singlet zero lies below the triplet zero by \(E_T-E_S=J\), precisely the exchange splitting found from the total energies in Sec.~\ref{sec:pspin}.

\subsection{Neighboring and distant singlet zeros}\label{sec:qplace}
We now keep both final states in a spin singlet and change where the second electron is added. The common initial state has one refill on square 1. A second electron added on square 2 completes the neighboring singlet, while addition on square 3 puts one refill on each of two disconnected contacts.
Figure~\ref{fig:fourread}(a) gives the charge-transfer sources for these three states, in the same order as the last three rows of Fig.~\ref{fig:arr}(a). Each column has four donor contributions because any one of the four dopants can supply an electron. Both contacts contribute even when all added charge is on the same contact. Let \(c={\rm start,far,near}\) label the three pole kets from Fig.~\ref{fig:arr} and \(Z_c\) their energies. In each column \(\ket{q_{c,j}}\) is the hop out of dopant \(j\) acting on the full ket \(\ket{p_c}\). With \(g_{Q,\rm tot}\) the four-square return propagator, the plus signs in the drawing represent the first sum in
\begin{equation}
 \begin{aligned}
 \ket{q_c}=T_{\rm tot}\ket{p_c}&=\sum_{j=1}^4\ket{q_{c,j}},\\
 g_{Q,\rm tot}(Z_c)\ket{q_c}&=\sum_{j=1}^4g_{Q,\rm tot}(Z_c)\ket{q_{c,j}}=0 .
 \end{aligned}
 \label{eq:fourreturns}
\end{equation}
Here the subscript \({\rm tot}\) denotes operators on all four squares. The parent \(H_{\rm tot}\) is the sum of the two disconnected contact Hamiltonians, \(P_{\rm tot}\) pins all four dopants, \(Q_{\rm tot}=1-P_{\rm tot}\), and \(T_{\rm tot}=Q_{\rm tot}H_{\rm tot}P_{\rm tot}\). Each sum is taken within one column, so the near and far placements have distinct partners.

Donor 1 illustrates the distinction between the two placements. In the distant final state it releases an electron from a contact with \emph{one} refilled moment. In the neighboring final state, the same donor acts on a contact with \emph{two} refilled moments in a singlet. Donor 1 makes the same local hop in each drawing. The electronic state on which it acts, including the distribution of charge between contacts, is different. The sum in Eq.~(\ref{eq:fourreturns}) gives one source for each placement. At the zero it is the \emph{return} of that source that vanishes.

To read the binding energy from the charge-transfer response, we ask
how much the zero energy changes when we add the second electron.
The one-contact zeros \(\xi_0\), \(\xi_1\), and \(\xi_S\) correspond
to no refill, one refill, and two refills in a singlet, respectively.
Since contacts \(12\) and \(34\) are uncoupled, their constrained
energies add. By the spectral principle, the same sums give the
absolute zero energies of the four-square system.
We start with square 1 refilled, so the seventeen-electron initial
state has \(Z_{\rm start}=\xi_1+\xi_0\). Refilling the neighboring
square 2 changes contact \(12\) from one zeron to a singlet, giving
\(Z_{\rm near}=\xi_S+\xi_0\). Refilling the distant square 3 instead
places one zeron on each contact, giving \(Z_{\rm far}=2\xi_1\).
Both final singlets contain eighteen electrons. Subtracting the same
initial energy gives the two second-addition energies,
\begin{equation}
\begin{aligned}
 \omega_{\rm near}
 &= Z_{\rm near}-Z_{\rm start} \\
 &= (\xi_S+\xi_0)-(\xi_1+\xi_0)=\xi_S-\xi_1,\\[3pt]
 \omega_{\rm far}
 &= Z_{\rm far}-Z_{\rm start} \\
 &= (\xi_1+\xi_1)-(\xi_1+\xi_0)=\xi_1-\xi_0 .
\end{aligned}
\label{eq:zeros}
\end{equation}
Because \(\xi_a=E_a\) for each contact state, these differences
reproduce \(\mu_{\rm near}\) and \(\mu_{\rm far}\) in
Eq.~(\ref{eq:costs}).

Figure~\ref{fig:fourread}(b) shows how to identify each addition
energy directly in the charge-transfer response. For each placement
\(c={\rm near,far}\), we use its normalized source
\(\ket{\widehat q_c}=\ket{q_c}/\|q_c\|\) and plot the total return
amplitude in \(Q\),
\[
 R_c(\omega)=
 \bigl\|g_{Q,\rm tot}(Z_{\rm start}+\omega)\ket{\widehat q_c}\bigr\| .
\]
The horizontal axis is the energy supplied to add the second electron.
A zero of \(R_c\) means that the return amplitude vanishes in every
charge-transfer configuration for that source.

At \(U/t=8\) and \(\tau/t=0.05\), the distances to the nearest parent
eigenenergy, in units of \(t\), are \(0.001199\) for the neighboring
singlet and \(0.000781\) for the distant singlet, evaluated in their
respective charge and reflection sectors. Both zero energies are
therefore regular. Numerically, each source gives \(tR_c<10^{-12}\)
at its own zero and a nonzero return at the other. The neighboring
singlet gives the lower of the two zeros: less energy is required to
refill square 2 than square 3. Their spacing is the energy saved,
\begin{equation}
 \omega_{\rm far}-\omega_{\rm near}
 =(\xi_1-\xi_0)-(\xi_S-\xi_1)
 =2\xi_1-\xi_0-\xi_S=\bind .
 \label{eq:main}
\end{equation}

The two zero spacings thus answer different physical questions about
the same neighboring singlet. Keeping the refills on the same contact
and changing their spin to a triplet costs \(J\)
[Fig.~\ref{fig:ordered}]. Keeping their total spin zero and separating
them costs \(\bind=3J/4-V\) [Fig.~\ref{fig:fourread}(b)]. Virtual
hopping in the Hubbard contact makes the singlet exchange gain exceed
the repulsive cost \(V\). The spectral principle explains why that
binding energy can be read from the spacing of the charge-transfer
zeros.

\section{Discussion}\label{sec:discussion}

Earlier work identified a superconducting instability in systems with Green's-function zeros from the divergence of the pair susceptibility~\cite{Setty-Luttinger2020,Setty-Luttinger2021}. This leaves open which microscopic excitations carrying in-gap spectral weight~\cite{Wen2006,phillips2010,Eskes} can bind and how they relate to the loss of quasiparticle coherence signaled by these zeros. A close precedent is a composite fermion formed by adding an electron near an empty site, which can pair with a quasiparticle~\cite{YamajiImada2011}. Hidden fermions have also been linked to the anomalous self-energy~\cite{Sakai,SakaiHidden2016,Sakai2018}, and poles and zeros to the normal-state pseudogap and Fermi arcs~\cite{Vanacore-Phillips2018, dzyaloshinskii2003,YRZ,Stanescu,SakaiMotomeImada2009}. An exactly solvable doped Mott model exhibits superconductivity with an added weak attraction~\cite{PhillipsYeoHuang2020}. A neutral exciton has also been interpreted as a bound state involving valence and conduction bands of zeros~\cite{Fabrizio2024}. In our plaquettes both partners are charged excitations created by adding an electron to refill a doped hole.

Earlier pole--zero relations help clarify what information we need to identify the bound pair. In previous Luttinger-surface model the electron Green's function vanishes where the self-energy has a pole. Near that surface, exchanging the roles of the propagator and self-energy gives the scaling laws of the conformal infinite-body Sachdev--Ye--Kitaev model and accounts for the corresponding thermodynamics of the critical pair fluctuations~\cite{Setty-Luttinger2021}. Related work finds a pole--zero duality in the propagator of a composite fermion in a semi-holographic Mott model~\cite{Koegel2026}. Similar to poles, zeros of the electron Green's function can also carry information about symmetry and topology~\cite{Gurarie2011,Fabrizio2023,SettyZeros2024-2,SettyZeros2024,SettyZeros2024-3, Sangiovanni2023, Sangiovanni2024, Martin2024}. Connecting that information to a Hall conductance as obtained from requires further conditions~\cite{SettyZeros2024, SettyZeros2024-2, SettyZeros2024-3, Phillips2023}. Whether our zero spaces encode that response under twisted boundary conditions remains open~\cite{NTW}. Our results show that, at least for zeron binding, the information we need is particularly concrete: can we tell from a zero whether it is favorable for a second electron to refill the neighboring or a distant hole, does the binding energy equal that obtained from poles?

A single zeron illustrates the first step. In the strong-impurity limit, its electron-addition energy is the difference between two zeros of the charge-transfer response, one before the hole is refilled and one after~\cite{Mitra-Setty2026}. The pole--zero spectral principle tells us which state each zero represents. At a constrained eigenenergy outside the parent spectrum in the symmetry sector considered, the coupling \(T=QHP\) maps each constrained eigenstate to the charge-transfer source whose return vanishes at that energy [Fig.~\ref{fig:constraint}(b)]. This bijection follows from the nullity theorem~\cite{Gustafson1984,Vandebril2006} applied to the complementary blocks of \(E-H\) and its inverse, the same partition used in the Feshbach--Schur construction~\cite{Dusson}.

The state reached by creating a single zeron provides a common starting point for testing whether two zerons bind. Once the first electron has refilled a hole, does it cost less for a second electron to refill a neighboring hole than a distant one? In Fig.~\ref{fig:fourread}(b), the pole--zero map identifies the lower charge-transfer zero with the final singlet on neighboring squares and the higher zero with the final singlet on distant squares. Because the initial state is the same, the spacing between these zeros gives the energy required to separate the pair~\cite{Tsai}. The singlet--triplet splitting on the same bond [Fig.~\ref{fig:ordered}] independently determines the exchange \(J\). For the weak contact at \(U=8t\), virtual hopping between plaquettes produces a singlet exchange gain \(3J/4\)~\cite{Scalapino} that exceeds the spin-independent cost \(V\). This gives a binding energy \(3J/4-V\), while hopping out of a pinned dopant selects the charge-transfer source that reveals each singlet's energy.

Because the second refill carries electron-addition weight in both configurations, this energy difference suggests a spectroscopic test of binding. Tunneling has resolved in-gap spectral weight around dopants in lightly doped cuprates~\cite{Cai,Wen2024} and its redistribution with dopant separation~\cite{Wang2021-2}, while photoemission has tracked spectral-weight transfer with doping~\cite{Zhou2021-2}. The proposed test is to track the \emph{energy of the second refill} as the separation between doped holes is varied. For comparable local environments and a common initial-energy reference, binding would place the nearby-refill peak below the distant-refill peak. Identifying this transition in cuprates requires resolving its Cu and O orbital character~\cite{Emery}. In infinite-layer nickelates~\cite{LiNi,WangLeeGoodge2024}, the corresponding assignment must account for the coexistence of correlated Ni states and itinerant rare-earth states~\cite{Hepting}, as well as the substantial Ni \(3d\) character of the doped holes~\cite{Kourkoutis2021,Rossi}.

In conclusion, a single zeron shows how a Green's-function zero can fix the energy of an electron-addition peak~\cite{Mitra-Setty2026}. The pole--zero spectral principle generalizes this interpretation from one excitation to the constrained spectrum. By assigning states to null directions at each regular energy, it gives the binding of two zerons a dual description. The energy needed to separate the exchange-bound singlet in the doped-Mott sector is the spacing between the corresponding charge-transfer zeros. Could such zeron pairs contribute to superconductivity in doped cuprates or nickelates? Their dispersion would establish whether a pair can move between bonds~\cite{Setty2023-Exact}. In the cuprates, the pair amplitude would also need opposite signs on horizontal and vertical bonds to have \(d_{x^2-y^2}\) symmetry. The remaining question is whether local binding persists at finite doping and whether the resulting zeron pairs develop macroscopic phase coherence with finite superfluid stiffness. Establishing this in a cuprate or nickelate would link the in-gap excitations created by refilling doped holes to the pairs that carry the supercurrent.

\section{Acknowledgments}
 GPT-6.2 Astra was used for exact diagonalization calculations,  checking analytical calculations and manuscript plots.  C.S is supported by Iowa State University start-up funds and Laboratory Directed Research and Development program at Ames Lab  with the U.S. Department of Energy.
\appendix
\section{Microscopic origin of the zeron binding energy}\label{app:virtual}

We compare the same two placements as in Fig.~\ref{fig:arr}(a). With the hopping \(\tau\) between plaquettes turned off, a refill has the same energy on every square. Turning on \(\tau\) lowers the energy in both placements. To obtain the binding energy we must therefore calculate how much the two distant refills gain as well as how much the neighboring singlet gains.

\noindent\emph{Virtual hopping on one contact.} 
With both dopant corners pinned, each square has three active sites. The contact in Fig.~\ref{fig:read}(a) couples their even end orbitals \(s_{i\sigma}\) through \(\tau K\), where \(K=-\sum_\sigma(s^\dagger_{1\sigma}s_{2\sigma}+{\rm H.c.})\). A single hop changes the charge on each square. In the one-refill sector it could interchange the refilled and unfilled squares, but the local hole singlet and refilled doublet have opposite reflection parities. The even contact preserves both parities, so the matrix element for this interchange vanishes. A hop can still reach an excited product state. A second hop restores the low-energy charges. In the two-refill sector a different electron can return, exchanging the two spins. The relative sign of the two spin components in Fig.~\ref{fig:arr}(b) then distinguishes the singlet from the triplet.

Let \(X=0,1,S,T\) label no refill, one refill, and two neighboring refills in a singlet or triplet. Write \(E_X^{(0)}\) for the energy of the uncoupled plaquettes in that state. Writing \(E_X=E_X^{(0)}-L_X+O(\tau^4/t^3)\), we obtain the lowering \(L_X\) in each fixed spin and reflection sector from
\begin{equation}
  L_X=\tau^2\sum_{\nu}
     \frac{|\langle\nu|K|X\rangle|^2}{E_\nu^{(0)}-E_X^{(0)}}.
  \label{eq:pert}
\end{equation}
The sum runs over excited product eigenstates of the two isolated three-site Hubbard units reached by one hop. The expansion holds at fixed \(U/t\) for hopping small compared with these excitation energies. Reversing the sign of all electron operators on one square changes the sign of \(\tau\) and leaves the spectrum invariant, so only even powers enter.

\noindent\emph{Exchange, density interaction, and binding.} 
At fixed placement the splitting \(E_T-E_S\) gives \(J\). To extract the spin-independent interaction \(V\), average over the singlet and three triplets, giving \(\bar E_2=(E_S+3E_T)/4\). The neighboring placement then has total energy \(\bar E_2+E_0\), compared with \(2E_1\) for the distant placement. Substituting the hopping shifts gives, to second order,
\begin{equation}
 \begin{aligned}
 J &= L_S-L_T,\\
 V &= 2L_1-L_0-(L_S+3L_T)/4 .
 \end{aligned}
 \label{eq:L}
\end{equation}
For neighboring refills one contact gains \(L_S\) and the contact with two open holes gains \(L_0\). For distant refills each contact gains \(L_1\). The difference is therefore
\begin{equation}
 \bind=2E_1-(E_S+E_0)
       = L_S+L_0-2L_1+O(\tau^4/t^3).
 \label{eq:microbind}
\end{equation}
This is the microscopic origin of \(3J/4-V\) in Eq.~(\ref{eq:JV}). At \(U=8t\), the sums in Eq.~(\ref{eq:pert}) give \((L_0,L_1,L_S,L_T)=(0.229335,0.190511,0.223072,0.086644)\,\tau^2/t\). The singlet exchange gain exceeds the positive \(V\), giving \(\bind=0.07139\,\tau^2/t\) to leading order. At \(\tau=0.05t\) this predicts \(0.0001785t\). Exact diagonalization of the two placements gives \(0.00017832t\).

\bibliography{references}
\end{document}